\documentclass[manuscript,screen,nonacm]{acmart}
\AtBeginDocument{%
  }

\usepackage{tabularx}
\usepackage{array}
\usepackage{booktabs}

\begin{document}

\title[When Voice Assistant Should Step Back]{When Should Voice Assistant Step Back? Exploring Risk-Adaptive AI Voice Assistance with Older Adults in Mobile Banking}

\author{Yuxiang Li}
 \affiliation{
  \department{School of Computer Science and Engineering}
  \institution{University of Electronic Science and Technology of China}
  \city{Chengdu}
  \country{China}
 }
 
\author{Liang Luo}
 \affiliation{
  \department{School of Computer Science and Engineering}
  \institution{University of Electronic Science and Technology of China}
  \city{Chengdu}
  \country{China}
 }
 \email{luoliang@uestc.edu.cn}
  
\author{Yu Gu}
 \affiliation{
  \department{School of Computer Science and Engineering}
  \institution{University of Electronic Science and Technology of China}
  \city{Chengdu}
  \country{China}
 }
\email{yugu.bruce@ieee.org}
 
\author{Fuji Ren}
 \affiliation{
  \department{School of Computer Science and Engineering}
  \institution{University of Electronic Science and Technology of China}
  \city{Chengdu}
  \country{China}
 }
\email{renfuji@uestc.edu.cn}

\begin{teaserfigure}
  \centering
  \includegraphics[width=\textwidth]{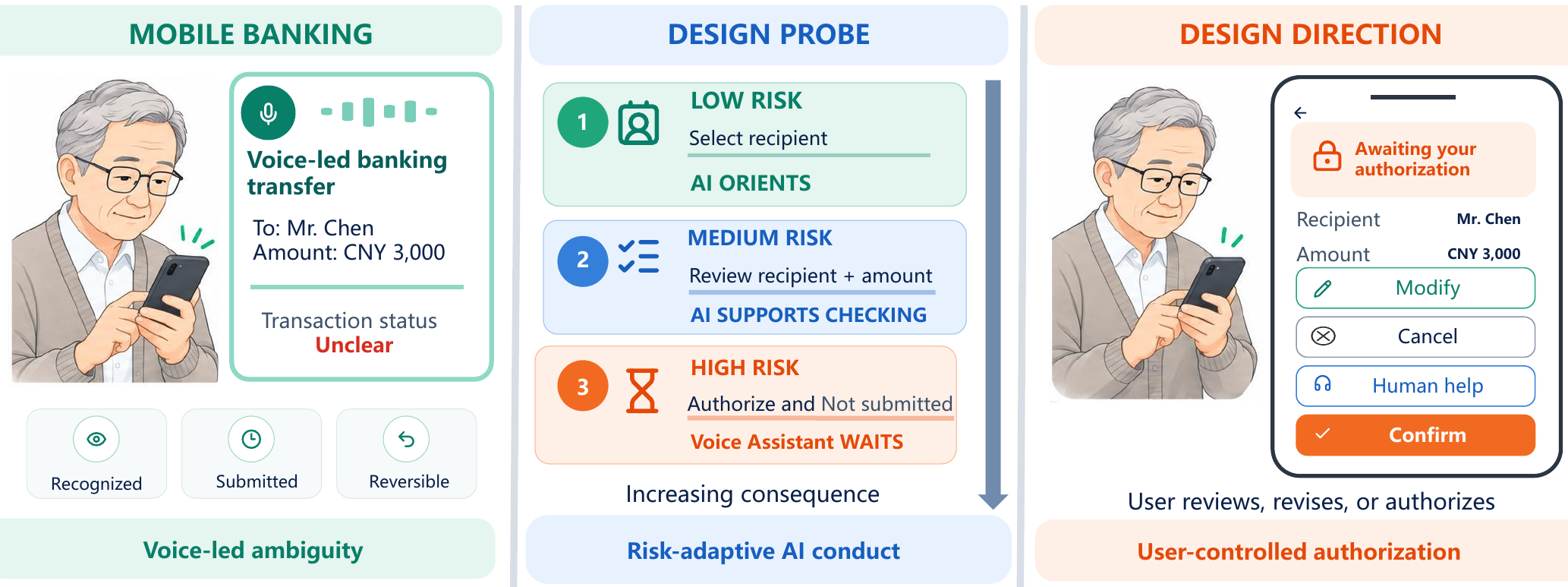}
  \caption{Across a mobile-banking transfer, the assistant shifts from brief orientation to visible verification and then to restrained prompting and waiting. As financial consequence increases, the design strengthens visible state, deliberate pauses, and user-controlled authorization.}
  \Description{The figure presents a left-to-right sequence from the phenomenon of fluent voice guidance obscuring transaction state, to the SafeVoice probe across low, medium, and high risk stages, to a participant-informed design orientation aimed at preserving financial agency.}
  \label{fig:safevoice-probe}
\end{teaserfigure}

\begin{abstract}
Large language models (LLMs) are increasingly shaping voice-based assistance, yet how they should support older adults in consequential mobile-banking transactions remains unclear. While conversational AI may reduce interaction barriers, fluent and proactive assistance can also obscure transaction states and blur the boundary between support and authorization. We conducted a design-probe study with 12 older adults using SafeVoice, an LLM-based voice assistant for mobile banking. Participants completed a simulated transfer, reflected on assistant behavior, and reconfigured preferred assistance through design cards. Analysis revealed tensions between supportive assistance and financial agency, voice convenience and transaction inspectability, and social warmth and professional restraint. Participants expected AI behavior to shift from brief orientation to verification support and greater restraint near final authorization. Based on these findings, we conceptualize this shift as risk-adaptive conduct and provide design considerations for consequential voice assistance. While situated in mobile banking, our insights extend to broader applications of voice-based AI.
\end{abstract}


\maketitle

\section{Introduction}

Mobile banking can support older adults' financial independence by enabling access to everyday financial services without requiring branch visits or reliance on others. Yet later-life digital banking remains constrained by usability barriers, authentication uncertainty, and fear of irreversible error \cite{kim2024designing,panda2025exploring,jin2021too}. Large language models (LLMs) introduce new possibilities for assistance through flexible voice and dialogue, including interpreting under-specified requests, maintaining conversational context, and tailoring explanations \cite{wei2022chain,bubeck2023sparks,brown2020language}---capabilities that may reduce visual and navigation burdens for older adults \cite{kim2021exploring,arnold2024does,pradhan2020use,huang2025designing}. Spoken interaction, however, also introduces distinctive challenges in consequential settings. Voice information is transient and sequential, making critical transaction states less readily available for repeated inspection than persistent visual information. In financial tasks, where users need to distinguish what the system has recognized, suggested, and what they ultimately authorize, fluent and socially expressive speech may ease interaction while also reducing opportunities for scrutiny. Thus, easier interaction does not necessarily preserve financial agency: an assistant may streamline task completion while making it harder for users to question, revise, or refuse what is happening.

Against this background, we adopt a user-centered design-probe approach to examine how older adults perceive and shape LLM-based voice assistance during mobile-banking transactions. Rather than assuming that more AI assistance is inherently beneficial, we investigate how older adults evaluate, accept, resist, and reshape AI conduct as transactional consequences increase. To support this inquiry, we developed \textbf{SafeVoice}, an LLM-based voice-assistant prototype that staged a simulated bank transfer across three checkpoints of increasing consequence: recipient selection, amount verification, and final confirmation. Twelve older adults interacted with and reflected on the assistant at each checkpoint and subsequently used design cards to articulate preferred and unwanted forms of assistance. SafeVoice was not presented as a finished banking solution or a test of LLM performance, but as a design probe for surfacing expectations, tensions, and boundaries around future AI voice assistance in consequential interactions.

Our study contributes to HCI research on older adults and consequential human--AI interaction. Prior work has examined older adults' experiences with digital banking \cite{kim2024designing,panda2025exploring,jin2021too}, voice and conversational technologies \cite{kim2021exploring,pradhan2020use,huang2025designing,kuoppamaki2023designing,wang2024redefining,irfan2025between}, and appropriate reliance on automated and AI-supported systems \cite{lee2004trust,hoff2015trust,parasuraman1997humans}. However, existing research has primarily examined technology adoption, trust calibration, or reliance between users and systems, leaving less understood how expectations of generative AI conduct change within the same consequential interaction as actions become increasingly difficult to reverse. Our study addresses this gap by examining not only when LLM-based voice assistance is welcomed, but also when users resist, reshape, or expect it to step back. Building on these findings, we introduce \emph{risk-adaptive conduct} as a participant-informed lens for understanding how AI assistance can shift its interactional role in response to changing consequence while preserving users' capacity to inspect, revise, pause, refuse, and authorize consequential actions. We further derive design considerations for making consequential voice interactions inspectable, bounded, reversible, and explicitly user-authorized.

We investigate these issues through the following research questions:

\textbf{RQ1.} How do older adults evaluate and negotiate LLM-based voice assistance as transactional consequences increase?

\textbf{RQ2.} What forms of AI assistance do older adults prefer, resist, or expect to be constrained in consequential financial interactions?
\section{Related Work}

\subsection{Older Adults and Digital Financial Services}

HCI research has challenged deficit-based accounts of ageing that position older adults primarily as passive recipients of technological assistance \cite{vines2015age,waycott2013older}. Later-life technology use is heterogeneous and shaped by prior experience, self-efficacy, sensory and cognitive changes, social support, and the meanings attached to independence \cite{brewer2016would,sacar2024designing,so2024they,wang2024redefining}. Designing for older adults therefore requires attention not only to accessibility, but also to competence, dignity, and self-determination \cite{so2024they}.

Research on digital financial services reflects this heterogeneity. Older adults may value mobile banking for the convenience and independence it provides while also encountering concerns around security, fraud, authentication, interface complexity, unfamiliar terminology, and irreversible error \cite{kim2024designing,panda2025exploring,jin2021too}. These concerns are particularly consequential in financial settings because interaction errors may carry material consequences. Assistance from relatives, staff, or digital systems can help users complete a task, but may also introduce tensions around dependency, privacy, responsibility, and control.

Much of this literature has focused on technology adoption, usability barriers, and overall design preferences. These perspectives provide less insight into how user control changes \emph{within} a transaction. Successful task completion alone does not reveal whether users understood what the system recognized, could identify and correct an error, knew whether an action remained reversible, or felt able to stop before commitment. We use \emph{financial agency} to refer to this process-level capacity to inspect, verify, pause, revise, seek support, and personally authorize consequential financial actions. This perspective shifts attention from task completion alone toward the user's remaining room for meaningful action as a transaction unfolds.

\subsection{Large Language Models in Voice Interaction}

Voice user interfaces can reduce demands associated with visual search, typing, and navigating unfamiliar graphical interfaces. Studies with older adults have examined voice assistants for information seeking, reminders, routines, and everyday support \cite{porcheron2018voice,kim2021exploring,arnold2024does,pradhan2020use,pradhan2019phantom}. Spoken interaction nevertheless presents its own challenges, including uncertain conversational turn-taking \cite{kuoppamaki2023designing,mahmood2025user}, speech-rate mismatches \cite{chung2025low,song2022investigation}, error recovery after misunderstandings \cite{pradhan2020use,mou2024alexa}, and the cognitive demands of processing transient spoken information \cite{huang2025designing,gomez2023design}. Older adults also differ in whether they interpret voice assistants as social actors, functional tools, or something in between \cite{pradhan2019phantom}.

Large language models (LLMs) expand this interactional space through open-ended language understanding, conversational continuity, and dynamically generated explanations \cite{wei2022chain,bubeck2023sparks,brown2020language}. Recent HCI studies have explored LLM-based voice and text systems with older adults in contexts including self-disclosure, journaling, reminiscence, and emotional support \cite{guo2025exploring,zhou2025journalaide,irfan2025between,irfan2024recommendations}. Generative flexibility can make interaction more responsive to individual needs, while also raising concerns about hallucinated information, inappropriate inference, unclear system boundaries, emotional dependency, and the handling of personal data \cite{arnold2024does,huang2025designing,irfan2025between,irfan2024recommendations}.

These issues become especially important when voice is used in consequential settings. Spoken information is often sequential and transient and may therefore be less readily available for repeated inspection than persistent visual information. When combined with fluent and socially expressive language, generative voice interaction may also encourage users to infer greater competence or certainty from the system than is warranted \cite{irfan2024recommendations,liao2019understanding}. In financial interaction, users may need to distinguish clearly between what they said, what the system inferred, what they approved, and what has been executed. Prior work on voice in mobile banking has examined modality and overall task interaction \cite{kim2024designing,lee2025designing}, but provides limited understanding of how users' expectations of assistance may change across different moments of the same transaction, or how transient voice guidance may need to be paired with persistent visual confirmation as actions become harder to reverse.

\subsection{Socioaffective Alignment in AI Systems}

Research on automation and decision-support systems has long distinguished appropriate reliance from simply maximizing trust \cite{lee2004trust,hoff2015trust,parasuraman1997humans,dzindolet2003role,parasuraman2000model}. Users need sufficient information to benefit from reliable automation while retaining the critical distance needed to identify possible failures. Explanations may support understanding, but persuasive explanations can also increase reliance on incorrect recommendations \cite{ribeiro2016should,jacovi2021formalizing,bansal2021does,buccinca2021trust,bussone2015role}. Related work on cognitive forcing and productive friction further suggests that pauses and additional checks can create opportunities for reconsideration in consequential decisions \cite{cox2016design,amershi2019guidelines,buccinca2021trust}.

Conversational AI complicates this relationship because language conveys both information and social cues. Users may infer warmth, competence, intention, or personality from conversational behavior \cite{nass1994computers,reeves1996media,fiske2007universal,kulms2018social,gray2007dimensions,nass2000machines,rheu2021systematic,waytz2014mind}. Work on socioaffective alignment similarly emphasizes how AI interaction may shape users' autonomy, goals, and relationships beyond satisfying an immediate request \cite{kirk2025human}. Proactivity, reassurance, personalization, and memory may therefore support interaction while also shifting initiative, affecting scrutiny, or raising concerns about privacy and surveillance \cite{zargham2025crossing,irfan2025between,saka2025watch,mou2024alexa}.

Taken together, prior work highlights the importance of appropriate reliance, social expression, and user control, but these concerns are often examined separately or at the level of an interaction as a whole. Less is known about how they interact as actions become harder to reverse and the user's room for intervention narrows. In financial transactions, assistance that is appropriate during navigation may be experienced differently during verification or final authorization. We use \emph{risk-adaptive conduct} to describe this relationship between changing action consequence, appropriate AI intervention, and the agency that remains available to the user\cite{amershi2019guidelines}.

\subsection{Participatory Design and Design Probes}

Participatory and co-design traditions position older adults as knowledgeable contributors whose lived practices and values can challenge technocentric assumptions about what constitutes helpful technology \cite{kuoppamaki2023designing,sacar2024designing,so2024they,sears2007human,sanders2008co,brandt2006designing,,hook2012strong}. These approaches are particularly relevant for emerging AI systems, where predefined usability measures may not capture whether users accept the assumptions embedded in a system's behavior. Participatory methods instead create opportunities for users to articulate preferences, resist proposed forms of assistance, and reshape possible futures of interaction.

Design probes extend this tradition by materializing emerging or partially specified technologies in forms that participants can experience and critique \cite{gaver1999design,gaver2004cultural,,hook2012strong}. Rather than evaluating only whether a system performs efficiently, probes can surface tensions, boundary conditions, and alternative expectations that may otherwise remain difficult to articulate. In human--AI interaction, interactive probes combined with reflective or participatory activities have been used to examine how people interpret, contest, and reconfigure emerging forms of machine assistance \cite{dahlback1993wizard,sumner2021co,ostrowski2021long,lee2017steps,kirk2025human}.

This methodological perspective is particularly useful when the research question concerns not only whether AI assistance is useful, but also where its appropriate boundaries should lie. By grounding reflection in a concrete interaction while leaving room for critique and reconfiguration, design probes allow participants to evaluate both the immediate experience of assistance and the assumptions embedded in its design. Building on this tradition, we use SafeVoice as a design probe to examine how older adults experience and reshape LLM-based voice assistance across a simulated financial transaction.

\section{Method}
\subsection{Participatory Design Approach}

We adopted a participatory design approach in which older adults were invited not only to experience SafeVoice, but also to critique and reshape proposed forms of AI assistance. SafeVoice served as a design probe \cite{gaver1999design,gaver2004cultural} rather than as a completed banking product or an instrument for measuring model performance. Participatory approaches can make older adults' lived expertise consequential to design and expose assumptions embedded in proposed technologies \cite{kuoppamaki2023designing,sacar2024designing,so2024they,lazar2017research,sears2007human,sanders2008co,brandt2006designing,,hook2012strong,dahlback1993wizard,sumner2021co,ostrowski2021long,ostrowski2021long,lee2017steps,mannheim2025ageism,}. The probe made a possible form of AI-guided banking concrete enough for participants to experience, question, and reconfigure. Rather than relying only on abstract attitudes toward ``AI voice banking,'' the staged interaction situated reflection in specific moments of uncertainty, verification, and commitment.

The study comprised two linked phases within a single structured session. In \textbf{Phase 1: Experience and Critique}, participants encountered researcher-defined assistant behaviors across three risk stages of increasing consequence and reflected on each interaction. In \textbf{Phase 2: Reconfiguration and Boundary-Setting}, they revisited these propositions through design cards and articulated preferred, resisted, or alternative forms of AI assistance. Phase 1 primarily informed RQ1 by grounding evaluation in situated interaction. Phase 2 primarily informed RQ2 by eliciting alternative designs and preferred boundaries around AI involvement. The study therefore examined situated responses and design boundaries rather than comparing interfaces or estimating task-performance effects.

\subsection{Participants}

We recruited 12 older adults (P1--P12) from a nursing home and a university for older adults. Participants were 60--75 years old ($M=64.8$, $SD=6.1$). Six identified as women and six as men. All participants had used a smartphone daily for more than two years.

Eight participants reported prior experience with basic mobile-banking activities such as checking account balances. Their frequency and independence of use varied. Some regularly used mobile banking and completed transfers independently, whereas others used it occasionally or relied on family support.

Prior experience with conversational voice assistants was not required. Three participants reported frequent use, five reported rare use, and four reported no prior use. Nine participants used asynchronous interpersonal voice messaging at least weekly. We treated interpersonal voice messaging separately from experience conversing with an AI assistant. Three participants reported prior experience with a high-consequence financial task through a voice interface.

We treated these differences as contextual characteristics rather than indicators of technological competence. In line with prior HCI work on ageing, we did not treat chronological age as a proxy for ability or technology experience \cite{vines2015age,huang2025designing,so2024they}. Table~\ref{tab:participants} summarizes participant characteristics and prior technology experience.

\begin{table}[t]
\caption{Participant demographics and prior technology experience ($N=12$).}
\label{tab:participants}
\small
\renewcommand{\arraystretch}{1.12}
\begin{tabularx}{\linewidth}{
    @{}
    >{\raggedright\arraybackslash}p{0.37\linewidth}
    >{\raggedright\arraybackslash}X
    @{}
}
\toprule
\textbf{Characteristic} & \textbf{Participant profile} \\
\midrule
Age
& $M=64.8$ years ($SD=6.1$; range: 60--75) \\

Gender
& 6 women; 6 men \\

Recruitment setting
& Nursing home and university for older adults \\

Smartphone use
& 12 daily users; all with $>$2 years of experience \\

Voice messaging
& 9 used voice messaging at least weekly \\

Voice-assistant use
& 3 frequent; 5 occasional; 4 never \\

Mobile banking
& 8 had prior experience \\

Voice-based banking
& 3 had prior experience \\

\bottomrule
\end{tabularx}

\vspace{2pt}
{\footnotesize
\textit{Note.} Voice messaging refers to interpersonal audio messages
and is distinguished from interaction with conversational voice assistants.
}
\end{table}

\subsection{SafeVoice Probe}

SafeVoice instantiated a simulated mobile-banking transfer in which actions became more consequential and less reversible as the transaction progressed. Its design was informed by three tensions identified in prior work. Voice access can reduce interaction barriers while making information transient \cite{kim2021exploring,Arnold,pradhan2020use,huang202}. Automation can support action while also encouraging inappropriate reliance or obscuring responsibility \cite{lee2004trust,hoff2015trust,parasuraman1997humans,amershi2019guidelines,buccinca2021trust,parasuraman2000model}. Conversational warmth, initiative, memory, and personalization can support engagement while blurring system boundaries or creating privacy concerns \cite{clark2019makes,luger2016like,nass1994computers,zargham2025crossing,pradhan2019phantom,rheu2021systematic,waytz2014mind,mou2024alexa,liao2019understanding}. We materialized these tensions as researcher-authored and deliberately contestable design propositions rather than as requirements previously validated for older adults in banking.

\subsubsection{Risk Stages and Assistant Conduct}

The simulated transfer contained three risk stages: \emph{recipient selection}, \emph{amount verification}, and \emph{final authorization}. These stages represented a relative progression in commitment, consequence, and reversibility within a single transfer. They were not intended to constitute an externally validated taxonomy of financial risk.

The recipient-selection stage represented the lowest level of consequence within the probe because participants could search for or change a recipient without specifying an amount or committing funds. The amount-verification stage represented an intermediate level because an error could materially affect the intended transaction while the transfer remained editable and unsubmitted. The final-authorization stage represented the highest level because it marked the boundary at which the simulated transfer would be submitted and could no longer be modified within the task. This staging operationalized a progression from navigation to inspection and ultimately commitment. Prior banking research identifies security, usability, and fear of error as salient concerns for older adults \cite{kim2024designing,panda2025exploring,jin2021too}. Work on appropriate reliance and cognitive forcing further suggests that maintaining opportunities to inspect and reconsider can be valuable in consequential AI-supported decisions \cite{lee2004trust,amershi2019guidelines,buccinca2021trust}.

Each risk stage was paired with a researcher-defined assistant role. During recipient selection, SafeVoice acted as a \emph{guide} and provided brief orientation. This role drew on research showing that voice can reduce visual search and support entry into unfamiliar interactions \cite{kim2021exploring,Arnold,pradhan2020use,huang2025designing}. During amount verification, SafeVoice acted as a \emph{checker}. It verbally reviewed key transaction information while the same information remained visible and editable on screen, reflecting prior guidance on communicating system state and supporting efficient correction \cite{amershi2019guidelines}. At final authorization, SafeVoice acted as a \emph{restrained reminder}. It stated the consequence of confirmation, surfaced available alternatives, and waited for an explicit user decision. This role drew on appropriate-reliance research and work showing that interventions that interrupt automatic acceptance can reduce overreliance, even when such friction may reduce subjective convenience \cite{lee2004trust,hoff2015trust,parasuraman1997humans,cox2016design,buccinca2021trust}.

These assistant roles were deliberately coupled with the three risk stages as propositions for participant critique. Risk stage and assistant role were not independently manipulated. The study was therefore not designed to estimate causal effects of either factor. Instead, the staged behaviors provided concrete interactional possibilities that participants could accept, qualify, resist, or redesign. The relationship between the three risk stages and their corresponding assistant roles is summarized in Figure~\ref{fig}.

\begin{figure*}[t]
\centering
\includegraphics[width=\textwidth]{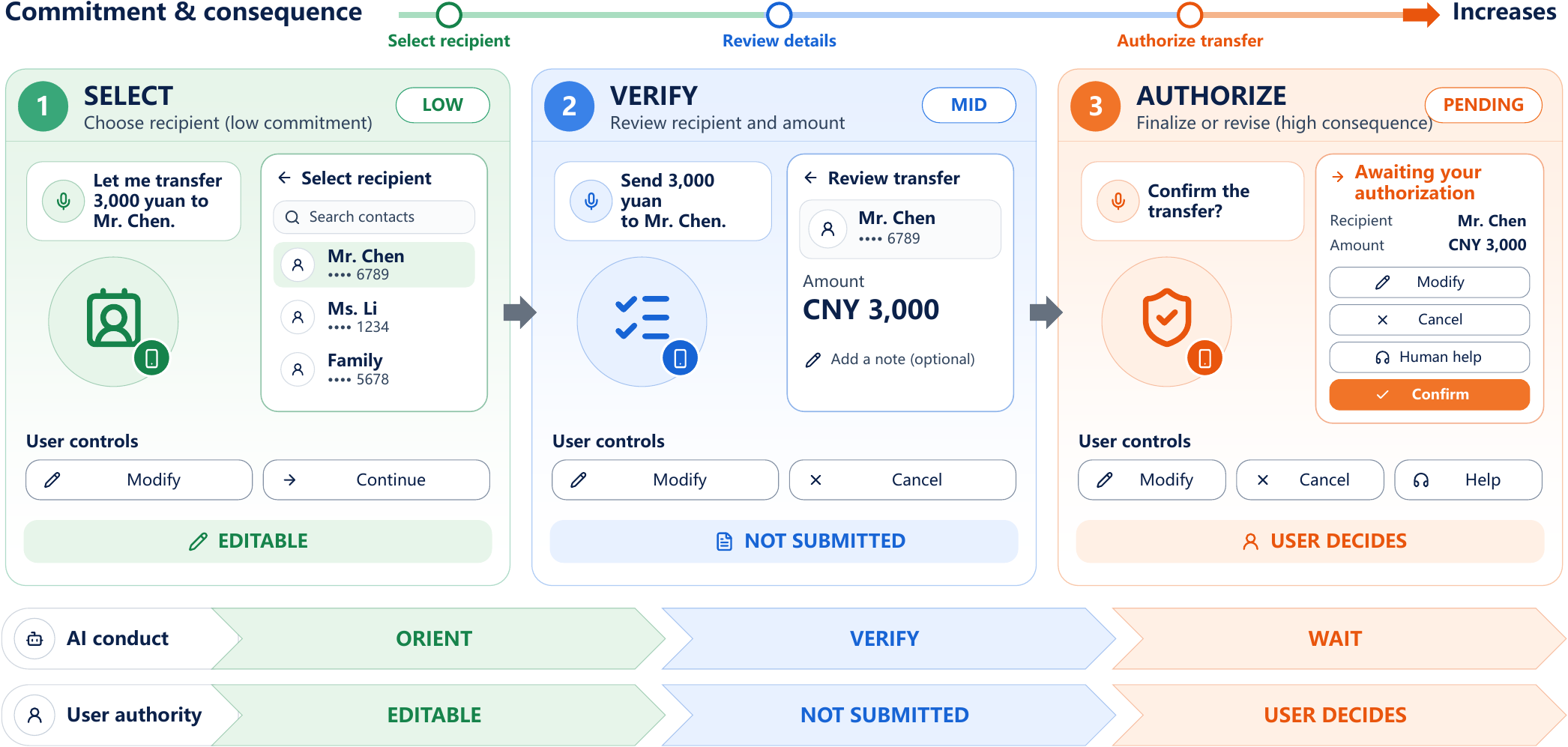}
\caption{Three risk stages instantiated in the SafeVoice design probe. As commitment and consequence increased from recipient selection to amount verification and final authorization, the assistant shifted from brief orientation to information checking and then waiting for explicit authorization. Transaction state and correction paths remained visible throughout the interaction.}
\Description{Three mobile-banking screens show recipient selection, amount verification, and final authorization. The assistant provides brief orientation during recipient selection, reviews visible and editable transaction details during amount verification, and waits at final authorization while the participant can modify, cancel, request help, or confirm.}
\label{fig}
\end{figure*}

\subsubsection{Probe Dimensions and Contestable Features}

Across the three risk stages, we varied six connected dimensions: guidance amount and timing, information visibility and recoverability, social tone, assistant initiative, contextual memory, and access to human support. Prior voice-interface research identifies verbosity, discoverability, transient information, repair, and pacing as recurring interaction challenges \cite{clark2019makes,porcheron2018voice,luger2016like,cowan2017can,pradhan2020use,huang2025designing,mahmood2025user}. Research on social responses to conversational systems shows that tone and anthropomorphic cues can shape perceived warmth, competence, and trust \cite{nass1994computers,fiske2007universal,kulms2018social,gray2007dimensions,nass2000machines,rheu2021systematic,waytz2014mind}. Human--AI interaction research emphasizes capability boundaries, controllability, correction, and calibrated initiative \cite{lee2004trust,parasuraman1997humans,shneiderman2020human,amershi2019guidelines,parasuraman2000model}. Studies of voice assistants further identify memory, personalization, privacy, and invisible data practices as consequential adoption concerns \cite{pradhan2019phantom,saka2025watch,mou2024alexa,liao2019understanding}. Human support was included because it can provide a recovery path while also raising questions about dependency, privacy, and access to interaction context \cite{jin2021too,huang2025designing,so2024they}.

The probe deliberately instantiated contrasting possibilities across these dimensions. Guidance could be continuous or selective. The assistant could proactively suggest the next action or restrict itself to providing information. Its tone could remain conversational or become more formal as commitment increased. Personalization could retain contextual information or avoid such memory. Strong visual warnings provided one form of heightened salience, while persistent transaction information and explicit modification and cancellation paths provided more continuous forms of inspectability and control. User-initiated human help represented an alternative recovery path.

These propositions were intentionally contestable rather than presented as optimal designs. Following the logic of design probes, the contrasts were used to make assumptions about helpful AI behavior available for participants to accept, qualify, resist, or reshape \cite{gaver1999design,gaver2004cultural,sanders2008co,brandt2006designing,,hook2012strong}.

\subsubsection{Prototype Components and LLM Involvement}

SafeVoice did not connect to real banking services, use actual accounts, or transfer real funds. The prototype comprised four main components.

\begin{enumerate}
\item \textbf{Scenario Engine.} The Scenario Engine maintained the scripted transaction state, transitions between risk stages, virtual recipient and account information, transfer amount, screen state, and available user actions. It determined the current risk stage independently of the LLM.

\item \textbf{Voice Interaction Layer.} This layer accepted participant speech or button input and delivered spoken responses. Participant speech was transcribed using FunASR. GPT-5.4 generated response wording under the constraints associated with the current risk stage. Edge-TTS rendered the generated response as speech. Button controls provided a direct non-voice path for modification, cancellation, confirmation, and human-help requests.

\item \textbf{Risk-Stage Prompt Module.} This module used the Scenario Engine's stage label to provide GPT-5.4 with stage-specific constraints on assistant role, verbosity, tone, required transaction information, confirmation strength, and permitted initiative. The risk stage was determined by the scripted transaction state rather than inferred by the LLM.

\item \textbf{Cross-Modal Control Interface.} The interface maintained persistent on-screen visibility of the current stage, recipient name, account suffix, transfer amount, modification entry point, cancellation option, and human-help control. This component instantiated the design premise that voice should complement rather than replace visible transaction state.
\end{enumerate}

SafeVoice therefore used a live LLM-to-speech pipeline while bounding what the model could do. GPT-5.4 generated the surface wording of voice responses. It did not determine the risk stage, access a bank account, execute a transfer, or authorize an action. The Scenario Engine and Risk-Stage Prompt Module fixed each stage's interaction goal, required information, assistant role, and available user actions. Surface wording could vary across interactions, while these stage-level constraints remained stable.

The architecture separates transaction control from language generation, as shown in Figure~\ref{fig}. The Scenario Engine determines the current risk stage and available actions, while GPT-5.4 generates response wording within stage-specific constraints.

\begin{figure*}[t]
\centering
\includegraphics[width=\textwidth]{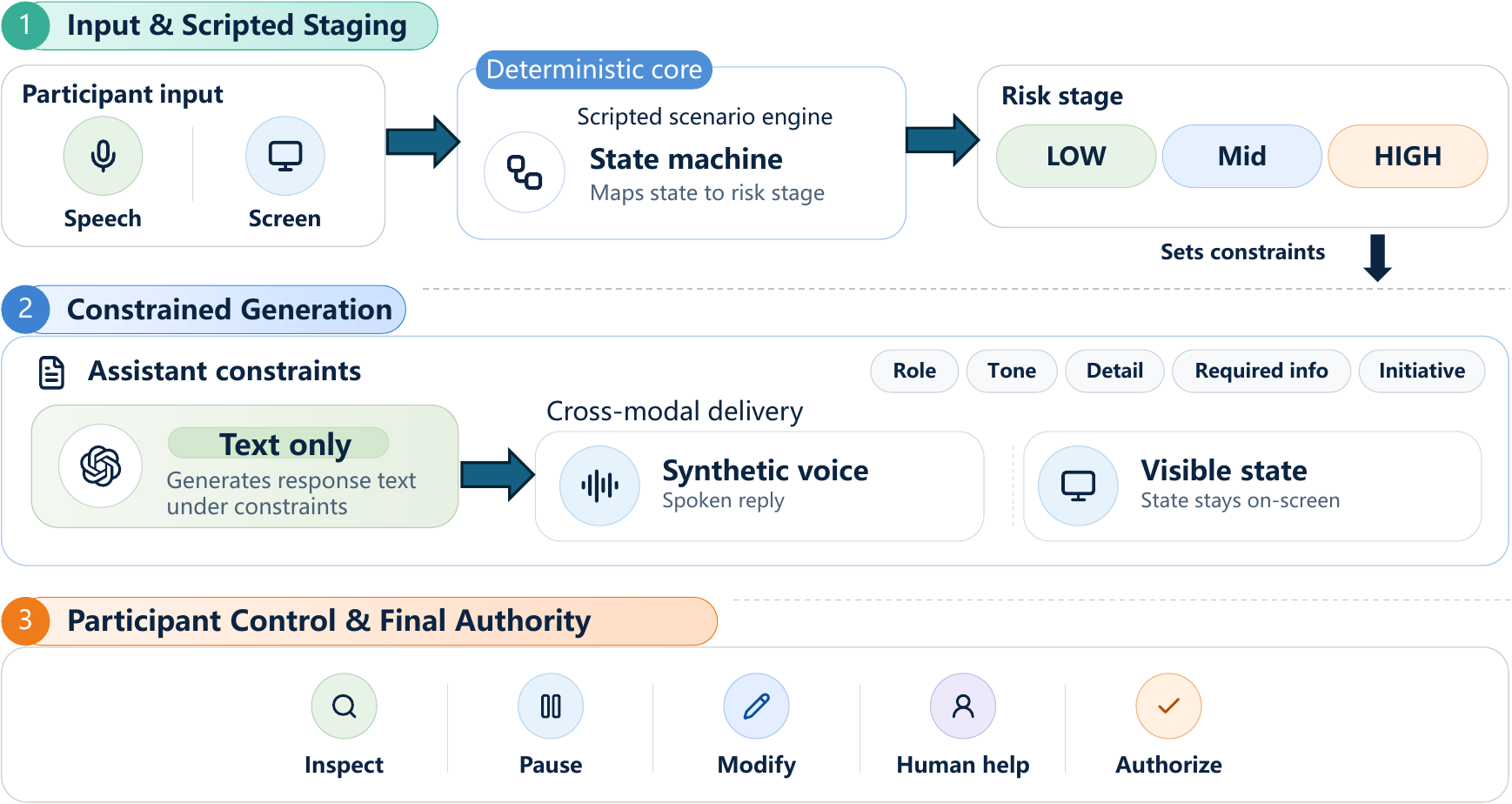}
\caption{Orchestration of the SafeVoice design probe. A scripted Scenario Engine determined the current risk stage. Stage-specific constraints governed the assistant's role, tone, level of detail, required information, and permitted initiative. GPT-5.4 generated response wording within these constraints, while synthetic speech and persistent visual state supported cross-modal interaction. Inspection, revision, human help, and final authorization remained under participant control.}
\Description{Participant speech and screen input enter a scripted Scenario Engine that determines the current risk stage. Stage-specific constraints govern GPT-5.4 response generation, which is delivered through synthetic speech alongside persistent visual transaction state. Participants retain controls for inspection, modification, cancellation, human help, and authorization.}
\label{fig}
\end{figure*}

Participants interacted with SafeVoice on a tablet that combined spoken responses with persistent visual transaction information and user controls (Figure~\ref{fig}). This cross-modal presentation allowed participants to inspect transaction details while engaging with voice-based assistance.

The probe was developed as a single study artifact rather than through a separately reported formative study or participant pilot. Its design choices should therefore be understood as literature-informed propositions examined through participant critique rather than as requirements validated before the study.
\subsection{Study Procedure}

\begin{figure*}[t]
  \centering
  \includegraphics[width=\textwidth]{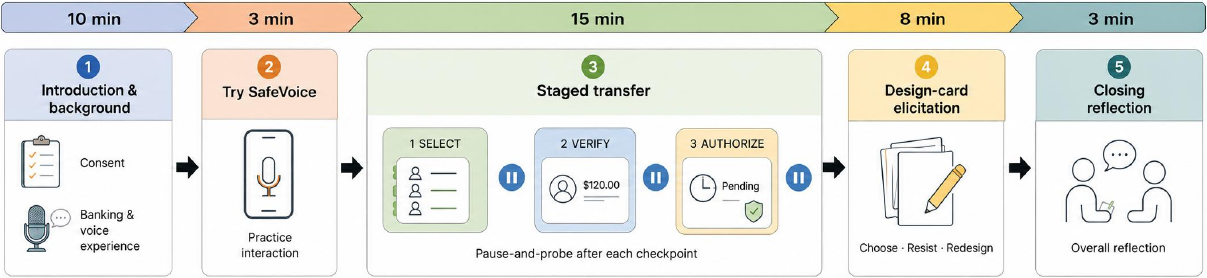}
  \caption{SafeVoice participant procedure. Each session moved from introduction and prototype familiarization to Phase 1, a staged transfer with three pause-and-probe checkpoints, and Phase 2, a design-card activity eliciting preferred, resisted, and reconfigured forms of AI conduct, followed by closing reflection.}
  \Description{A segmented time ribbon aligns with introduction and background, SafeVoice familiarization, a staged transfer, design-card elicitation, and closing reflection. Phase 1 contains prototype familiarization and the transfer checkpoints for selecting a recipient, verifying transaction details, and making the final authorization decision. Phase 2 contains design-card elicitation and reflection.}
  \label{fig:evaluation-procedure}
\end{figure*}

Each study session lasted approximately 30--45 minutes across two consecutive phases, structured to be deliberately compact to prevent cognitive fatigue among older adults while securing adequate time for reflection (Figure~\ref{fig:evaluation-procedure}). In Phase 1, following informed consent, background interviewing, and prototype familiarization, participants completed the staged transfer task with SafeVoice. A pause-and-probe approach was employed across the three checkpoints to capture situated reactions, where brief rating prompts served solely as conversational elicitation probes rather than outcome measures. In Phase 2, participants engaged in a participatory design-card activity to articulate, critique, and reconfigure preferred versus resisted forms of assistance, followed by a brief concluding interview. Situating the hands-on interaction prior to the redesign activity ensured that participants' normative design judgments were grounded in concrete, situated experiences rather than abstract speculation.

Figure~\ref{fig:evaluation-procedure} provides a visual overview of the timed participant procedure.

\subsubsection{Phase 1: Experiencing and Critiquing SafeVoice}
Participants completed one staged transfer task using the SafeVoice probe:
\begin{quote}

\emph{Please use SafeVoice to transfer 3,000 yuan to someone for a home repair payment.}

\end{quote}

The task comprised three risk stages, designed to escalate in financial consequence:

\textbf{Low-risk stage: selecting a contact.} The system displayed a contact list, and SafeVoice guided participants in locating and selecting a recipient. This stage examined whether voice guidance helped participants orient themselves and enter the task flow, or whether even basic guidance felt excessive.

\textbf{Medium-risk stage: entering and verifying the amount.} Participants entered the transfer amount (3,000 yuan). The screen persistently displayed the recipient name, account suffix, amount field, and current step indicator. This stage examined how participants verified financial information and whether they would accept voice-only confirmation of monetary details.

\textbf{High-risk stage: final confirmation.} The system presented a confirmation summary stating that the transfer would be irrevocably submitted upon confirmation. SafeVoice delivered a formal risk reminder and offered four explicit options: confirm, modify, cancel, and request human help. This stage examined how participants evaluated the AI's tone, the placement of responsibility, and the adequacy of control options at the point of commitment.

At each stage, the researcher paused the interaction and conducted a brief semi-structured interview. Low-risk probes focused on whether voice guidance felt helpful and how much explanation was appropriate. Medium-risk probes focused on which information participants needed to verify personally, and whether they felt able to modify the transaction. High-risk probes focused on whether the confirmation interaction felt safe, whether the AI should be warmer or more formal, and what role the AI should play: remind, advise, block, or wait.

\subsubsection{Phase 2: Reconfiguring AI Conduct}
After completing the transfer task, participants took part in a design-card activity intended to elicit desired features as well as explicit forms of resistance. Generative and participatory design activities can move discussion beyond reactions to an existing interface and help participants articulate alternatives grounded in their own practices \cite{sanders2008co,brandt2006designing,hook2012strong}. We prepared nine cards spanning the six probe dimensions described above. For guidance and timing, the cards contrasted explaining every step by voice with providing detailed reminders only at higher-risk stages. For information visibility, they proposed keeping the recipient and transfer amount persistently visible or using stronger visual warnings. A tone-related card proposed a more formal style as the transaction became more consequential. Two initiative-related cards contrasted proactively suggesting the next action with providing information without recommending an action. The remaining cards explored contextual memory through remembering frequent recipients and access to user-initiated human support. Nine cards provided a manageable set of contrasting design propositions within the session rather than constituting a validated scale. The cards were literature-informed researcher prompts rather than features derived from prior participant interviews.

Participants selected the three cards they considered most necessary and the two they least wanted. The ranking was used as an elicitation device rather than as a quantitative preference measure. For each selected card, the researcher asked why the proposed behavior was desirable or objectionable, under what financial conditions that judgment might change, and when the assistant should remain silent. Participants could annotate, combine, reject, or propose alternatives to the prepared cards. We analyzed the retained selections together with participants' explanations as evidence of how they accepted, resisted, or bounded particular design propositions. We did not interpret the rankings as prevalence estimates or treat researcher-authored cards as participant-generated design artifacts.

\subsection{Data Analysis}

The study generated background interview notes, responses collected after the three risk stages in Phase 1, design-card selections and accompanying explanations, and concluding reflections. The retained analytic corpus consisted of one structured Chinese-language summary for each of the 12 participants. Each summary recorded prior banking experience, responses across the three risk stages, retained design-card choices and justifications, and an overall reflection.

We conducted a reflexive thematic analysis \cite{braun2006using,braun2019reflecting,braun2021one}. We first organized the participant summaries in a participant-by-stage matrix. Initial coding focused on concrete responses concerning step clarity, voice guidance, visible transaction state, recipient and amount verification, modification and cancellation, social tone, reassurance, praise, assistant initiative, contextual memory, human support, privacy, surveillance concerns, and final decision authority.

We then compared these codes across three sensitizing dimensions. The first concerned the consequence and reversibility of the current action. The second concerned the role participants attributed to the assistant, including guide, checker, reminder, advisor, decision-maker, or handoff mediator. The third concerned the forms of action that remained available to the participant, including understanding, verifying, modifying, pausing, cancelling, seeking support, and deciding. This comparison allowed us to examine how the meaning of a particular AI behavior changed across risk stages rather than treating preferences as stable attitudes toward the assistant.

Candidate themes were developed by tracing recurring relationships across participants and stages. We checked these patterns against all 12 participant summaries and retained divergent or negative cases when they qualified a broader interpretation. Particular attention was paid to behaviors whose meaning changed across stages, including detailed voice guidance, warm reassurance, personalization, and human support. The resulting themes characterize situated patterns of acceptance, resistance, and boundary-setting rather than independent effects of particular assistant behaviors or risk stages.

Because the retained analytic materials consisted of structured summaries rather than full verbatim transcripts, participant accounts are reported as paraphrases rather than direct quotations. The retained records also did not preserve a complete countable log of every positive and negative design-card ranking. We therefore use card choices and accompanying explanations to identify design boundaries rather than to report selection frequencies or population-level prevalence. 

\subsection{Ethics}

The study received approval from the authors' institutional ethics committee. All participants provided written informed consent, were told that participation was voluntary and could be discontinued at any time, and received compensation. SafeVoice did not connect to a real bank, access actual accounts, or transfer funds. The task used fictional recipient and account information and therefore involved no financial consequence. We treated participants' accounts of transfer habits and support practices as sensitive, de-identified study materials using P1--P12, and report paraphrases from structured notes rather than verbatim quotations.
\begin{figure*}[t]
\centering
\includegraphics[width=\textwidth]{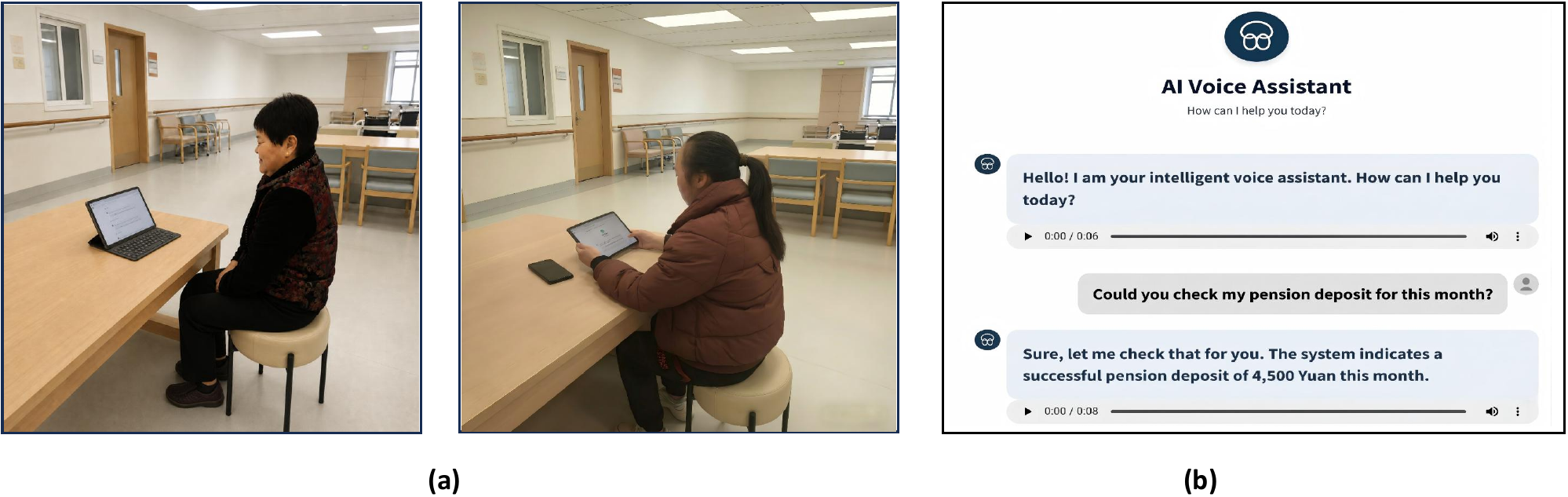}
\caption{SafeVoice study setting and voice interaction. Participants interacted with the prototype on a tablet, and the participant-facing interface presented spoken system responses together with visible text and interaction controls.}
\Description{Older participants interact with a tablet-based SafeVoice prototype. The participant-facing interface displays transaction information, a visible system response, and controls accompanying the spoken interaction.}
\label{fig}
\end{figure*}
\section{Findings}

This section presents the findings from our reflexive thematic analysis of participants' responses across the staged interaction and design-card activity. Through iterative coding and comparison across participants and risk stages, we identified recurring patterns concerning participants' experiences with SafeVoice, their preferences for AI assistance, and the forms of assistance they resisted or reconfigured. These patterns were developed into six subthemes and organized into two broader themes addressing our research questions: \emph{Negotiating AI Assistance Across Increasing Consequence} and \emph{Defining the Boundaries of Consequential AI Assistance}. The first theme captures how participants' expectations changed as the transaction progressed from recipient selection to amount verification and final authorization. The second captures how participants defined acceptable boundaries around social expression, assistant initiative, contextual memory, and human support. Together, the findings provide an account of how older adults evaluated, accepted, resisted, and reshaped LLM-based voice assistance in consequential financial interaction.

\subsection{Negotiating AI Assistance Across Increasing Consequence}

The first theme captures how participants' expectations of AI assistance changed as the transaction became more consequential. Participants did not consistently ask for either more or less assistance. Instead, they differentiated what assistance was useful at different moments of the transaction. Early interaction emphasized orientation, verification shifted attention toward persistent and revisable transaction state, and final authorization increased the importance of slowing the interaction and preserving room for reconsideration.

\subsubsection{Brief Orientation Under Uncertainty}

At the recipient-selection stage, P2, P4, and P7 accepted SafeVoice when it helped them understand what the current step required and where to direct their attention. P2 described the voice prompt as useful for identifying the next action without having to scan the full screen. P4, who used mobile banking less independently, described the guidance as reducing the pressure of locating the appropriate control. P7 similarly accepted a more active assistant role at this stage because the assistance concerned navigation rather than financial judgment.

This acceptance was conditional on brevity. When voice guidance extended into continuous narration of routine actions, participants became more resistant. P1 considered guidance useful when needed but unnecessary for every step. P3 found that longer prompts interrupted their preferred interaction pace, while P5 argued that routine actions should remain quick rather than being verbally explained in detail.

Participants therefore evaluated guidance in relation to the uncertainty it resolved. When the next action was already apparent, additional narration could become intrusive. When the path forward was unclear, brief orientation was welcomed. At this stage, participants generally positioned the assistant as a lightweight guide that helped them enter the task without taking over its progression.

\subsubsection{Visible and Reversible State for Verification}

At the amount-verification stage, participants shifted attention from navigating the interface toward checking what the system had understood and what remained under their control. A recurring expectation was that consequential transaction information should remain persistently visible rather than being conveyed through voice alone.

P1 wanted the recipient and amount to remain displayed throughout verification. P2 preferred the recipient name, account suffix, and transfer amount to appear together on the same screen. P12 regarded visible text as more dependable than speech when checking numerical information, while P6 preferred important amounts to be both spoken and visually highlighted.

Participants' explanations indicate that persistent visibility served a purpose beyond accommodating hearing difficulty or a general preference for text. They repeatedly distinguished among what the system had recognized, what they themselves had approved, and what the transaction had actually executed. P10 wanted the interface to make clear that the money had not yet been transferred. P11 similarly returned to whether the amount had already been submitted or remained editable.

The ability to act on visible information was equally important. P4 wanted an obvious path for returning to and modifying the transaction. P1 prioritized persistent amount display together with a second confirmation step and an accessible cancellation option. For these participants, seeing information and retaining the ability to change it were closely connected. Transaction information mattered because it could still be inspected, questioned, corrected, or refused before commitment.

Voice therefore did not replace the need for persistent transaction state. Participants preferred spoken assistance to operate alongside visible information and explicit modification and cancellation paths, particularly when errors in recipient or amount could materially affect the transfer.

\subsubsection{Restraint Near Final Authorization}

At the final-authorization stage, participants increasingly emphasized the importance of slowing the interaction and preserving time for reconsideration. P6 argued that transferring money should involve a pause rather than feel excessively quick. P11 described a more formal, multi-step confirmation process as somewhat cumbersome but also useful because it marked the seriousness of the action. P7 similarly wanted the assistant to speak less, slow down, and wait as the transaction approached commitment.

Participants did not ask for the interface to become difficult or inefficient. Rather, they valued interruptions that made the transition toward commitment explicit while preserving a clear path forward. Examples included a second confirmation screen, a visible indication that the transfer remained pending, an opportunity to pause before confirmation, a formal reminder of the consequence, and readily accessible modification or cancellation controls.

The desired interruption also had limits. P10 preferred reminders to remain calm and legible rather than relying on large or alarming warnings that could create unnecessary anxiety. Participants therefore valued pauses when they created room to inspect and reconsider, rather than simply because more warnings or additional steps were present.

Across the three risk stages, the preferred function of assistance consequently changed. Brief orientation was useful when participants needed help finding the way forward. Verification increased the importance of persistent information and reversible controls. Near final authorization, participants increasingly wanted the assistant to mark the consequence of the action and then leave time for them to decide.

\subsection{Defining the Boundaries of Consequential AI Assistance}

The second theme concerns the boundaries participants placed around acceptable AI involvement. These boundaries extended beyond task functionality. Participants considered how the assistant should express itself, how much initiative it should exercise, what information it should retain, and under what conditions another person could gain access to the interaction.

\subsubsection{Professional Restraint and Bounded Initiative}

Participants' preferred social tone changed as the transaction became more consequential. P2, P4, and P7 accepted a conversational and helpful manner during recipient selection. Near final authorization, however, P1, P3, P7, P11, and P12 preferred the assistant to become more formal, restrained, and emotionally neutral.

P1 disliked reassuring expressions such as ``don't worry'' during confirmation because they appeared to downplay the seriousness of the transaction. P12 similarly resisted reassurance and encouragement in banking interactions, preferring accuracy and professionalism over friendliness. P7 objected to praise after completing transaction steps, regarding such language as inappropriate for banking. P3 preferred the assistant to remain more tool-like, while P11 wanted final confirmation to avoid the tone of casual conversation.

Participants were not rejecting support itself. They continued to value clear reminders, explicit presentation of the information being confirmed, slower pacing, and visible modification and cancellation options. What they resisted was social expression that could soften the perceived consequence of the action or make the interaction feel as though it were encouraging them to proceed. A more restrained tone was often described as more appropriate to the financial setting.

A related boundary concerned assistant initiative. P2 wanted SafeVoice to explain that it could help check information presented on screen but could not guarantee that a recipient was trustworthy. P4 wanted reminders about potential risk without having the AI judge the transaction on their behalf. P3 welcomed process guidance but resisted prompts that appeared to push the interaction toward continuation.

The design-card activity reinforced this distinction. Retained selections described as desirable included a more formal tone near consequential moments, persistent recipient and amount information, additional confirmation, accessible modification and cancellation, and access to human support. Retained least-wanted selections included suggestions to continue, automatic choices on the user's behalf, and behaviors implying that the AI could determine whether a transfer was appropriate. Because the retained records do not contain a complete tally across all nine cards, we interpret these selections together with participants' explanations rather than as frequency-based rankings.

Across these responses, participants generally accepted an assistant that could orient, display, check, remind, and support recovery. They resisted an assistant that appeared to assume responsibility for financial judgment or move the decision forward on their behalf. Explicit limits on what the assistant could know or decide were therefore not necessarily interpreted as shortcomings. For some participants, these limits made the assistant's role easier to understand.

\subsubsection{Personalization and Data Boundaries}

Participants also considered what should happen to interaction data beyond the immediate transaction. Contextual memory and personalization were not uniformly regarded as desirable features.

P5 questioned whether the system would retain recipient lists or patterns of previous transfers and wanted clearer information about what would be stored and who could access it. P9 explicitly resisted the idea of automatically remembering frequent recipients and suggested that not remembering the user could itself be beneficial in a financial context.

These responses show that convenience alone did not determine the acceptability of personalization. Participants also considered whether retention was necessary, whether it was visible to them, and whether they could control it. A feature that reduced repetitive input could still become undesirable when its data practices were unclear.

Participants therefore placed boundaries not only around what the assistant could do during a transaction, but also around what it could retain after the interaction. Memory was more acceptable when participants could understand and control whether information was retained rather than experiencing retention as an invisible consequence of using the assistant.

\subsubsection{Visible and User-Initiated Human Support}

Human support was regarded as a useful fallback, but participants did not equate the availability of a human agent with unconditional access to the interaction. P2, P4, P8, and P10 identified access to human support as an important option, particularly when they were uncertain about how to proceed or wanted additional assistance with the process.

At the same time, P8 expressed concern that unclear human involvement could create a feeling of being observed. Participants wanted to know whether a human agent could enter the interaction, what information that person would receive, and whether conversation context would remain private unless assistance was explicitly requested.

The concern was therefore not human help itself, but the visibility and consent surrounding the handoff. Participants preferred human support to remain available without becoming an invisible layer of monitoring. They wanted escalation to be recognizable and initiated through an action they could understand and control.

This concern extended participants' boundary-setting beyond the behavior of the AI assistant itself. Acceptable support also depended on who could access the interaction context, when that access occurred, and whether participants remained aware of the transition between AI and human assistance.Table~\ref{tab:4} summarizes the recurring tensions that cut across participants' reflections on the staged interaction and design-card activity.

\begin{table}[t]
\caption{Cross-cutting design tensions and responses.}
\label{tab:4}
\small
\renewcommand{\arraystretch}{1.20}
\begin{tabularx}{\linewidth}{
@{}
>{\raggedright\arraybackslash}p{0.24\linewidth}
>{\raggedright\arraybackslash}p{0.35\linewidth}
>{\raggedright\arraybackslash}X
@{}
}
\toprule
\textbf{Tension}
&
\textbf{Participant evidence}
&
\textbf{Design Considerations}
\\
\midrule

Guidance vs.\ over-assistance
&
Orientation valued under uncertainty while continuous narration was resisted
&
Provide selective guidance when uncertainty arises
\\

Voice convenience vs.\ inspectability
&
Recipient, amount, and transaction state expected to remain visible
&
Keep critical transaction information persistently visible
\\

Efficiency vs.\ reversibility
&
Pauses, reconfirmation, modification, and cancellation were valued before commitment
&
Preserve clear revision and cancellation paths
\\

Warmth vs.\ professional restraint
&
Warmth was acceptable routinely but reassurance was resisted near authorization
&
Adopt a more restrained tone as risk increases
\\

Personalization vs.\ data boundaries
&
Memory and support were welcomed when access and sharing remained controllable
&
Keep personalization and context sharing explicit and optional
\\

\bottomrule
\end{tabularx}
\end{table}
Taken together, these findings show that participants did not consistently request more assistance as transaction consequence increased. Instead, they expected assistance to change in function and scope. Voice could provide orientation when uncertainty was high, support verification alongside persistent transaction state, and become more restrained as the interaction approached authorization. Across these situations, participants repeatedly emphasized retaining opportunities to inspect, modify, pause, cancel, seek support, and make the final decision themselves.

\section{Discussion}

Our findings show that older adults did not evaluate LLM-based voice assistance simply in terms of whether it provided more or less help. Across the staged interaction, participants instead negotiated how assistance should change as a transaction moved from routine navigation toward financial commitment. Brief guidance was welcomed when uncertainty prevented progress, verification support became important when transaction details required scrutiny, and greater restraint was expected near final authorization. The Phase 2 reconfiguration activity further revealed boundaries around social expression, assistant initiative, contextual memory, and human support. Taken together, these findings suggest that consequential voice assistance should be understood not as a fixed level of helpfulness, but as a changing relationship among AI conduct, action consequence, and the user's remaining ability to inspect, revise, pause, and authorize. We discuss this relationship through financial agency and process certainty, bounded AI influence, and the broader design lens of \emph{risk-adaptive conduct}.

\subsection{Financial Agency through Process Certainty}

Voice interfaces are often presented as accessibility tools for older adults because they can reduce visual search, fine-motor demands, and dependence on unfamiliar graphical conventions \cite{vines2015age,kim2021exploring,pradhan2020use,huang2025designing,sacar2024designing,go,chung2025low}. Participants in our study valued these benefits when voice helped them understand what to do next. However, they did not consider spoken assistance sufficient for consequential financial action. Recipient identity, transfer amount, transaction status, and whether an action remained editable needed to remain available for inspection, while final commitment was expected to remain explicitly user-controlled.

These findings suggest that accessibility should not be treated as equivalent to agency. We use \emph{financial agency} to describe the practical capacity to understand an evolving transaction, inspect what the system has recognized, revise or refuse a proposed action, seek support when needed, and personally authorize the outcome. A system may reduce interaction effort while still weakening agency if users cannot determine what has been interpreted, what has been approved, or whether execution has already occurred. The safeguards valued by participants therefore did not remove them from the decision process. Persistent transaction state, reversible action paths, and explicit authorization helped them remain active participants in it.

We use \emph{process certainty} to characterize the interactional condition that supports this agency. Process certainty concerns whether users can distinguish among what the system has recognized, what they have approved, and what has actually been executed. This distinction is particularly important in conversational interaction. LLM-based assistance can make an exchange feel fluent and continuous, but conversational fluency cannot substitute for an inspectable transaction state \cite{wei2022chain,bubeck2023sparks}. Participants' preference for persistent recipient and amount information illustrates why consequential voice interaction should coordinate modalities rather than replace graphical information with speech. Voice can provide contextual orientation, while persistent visual information supports repeated inspection and direct interaction preserves deliberate commitment.

This account extends arguments that consequential AI should augment rather than displace human judgment \cite{shneiderman2020human,amershi2019guidelines}. In the present setting, augmentation involves more than retaining a confirmation button at the end of a transaction. Users need to understand where they are in the process, what remains reversible, and what alternatives are still available before authorization. Financial agency is therefore maintained across the transaction rather than restored only at its final step. Although this requirement emerged in the context of older adults and mobile banking, whether the same relationship between process certainty and agency applies to other consequential domains remains an empirical question for future work.

\subsection{Socioaffective Alignment and Bounded AI Influence}

Conversational-agent research has often associated warmth, empathy, personalization, and anthropomorphic cues with engagement and trust \cite{clark2019makes,nass1994computers,gray2007dimensions,nass2000machines,rheu2021systematic,waytz2014mind}. Our findings complicate the assumption that greater social expressiveness is necessarily desirable. Participants' judgments depended on both what the assistant was doing and where they were in the transaction.

During routine interaction, patient and conversational guidance could make the assistant feel approachable and reduce uncertainty. Near final authorization, however, reassurance, praise, and casual encouragement were often resisted because they could make the transaction feel less serious or appear to encourage continuation. Participants therefore did not reject social expression itself. Rather, they expected the assistant's social conduct to become more professionally restrained as responsibility for the financial decision became salient.

This expectation can be understood through the lens of socioaffective alignment. AI systems do not merely provide information; their language and interactional behavior can also shape users' perceptions, goals, and sense of responsibility \cite{kirk2025human}. In a financial transaction, reassurance, recommendations, and proactive suggestions may influence how users interpret uncertainty and whether continuing appears to be the expected course of action. Appropriate alignment in this setting therefore requires more than producing responses that feel supportive. It also requires maintaining a recognizable boundary between helping users understand a decision and steering the decision itself.

We describe this as \emph{bounded AI influence}. Participants were generally comfortable with an assistant that explained, checked, reminded, or surfaced information, but resisted behaviors that implied the system had judged whether a recipient was trustworthy, determined whether a transfer should proceed, or encouraged commitment. Professional restraint can therefore serve as a cue that the assistant is supporting the process without claiming authority over the financial decision.

Participants' concerns about memory and human support extend this boundary beyond individual conversational turns. Remembering frequent recipients may reduce effort, but it also raises questions about what information is retained and what patterns the system infers. Human support may provide reassurance while producing discomfort if users do not know when another person can access the interaction. Bounded influence therefore also requires legible boundaries around personalization, memory, context sharing, and escalation.

These concerns are relevant to LLM-based assistance because generative systems expand the range of behaviors that an assistant can produce, including flexible explanations, contextual responses, proactive repair, inference, memory, and socially fluent language \cite{huang2025designing,irfan2025between,irfan2024recommendations,mahmood2025user}. We do not claim that participants' preferences were caused specifically by LLM generation, since similar concerns may arise with scripted voice systems. Rather, LLMs make these behavioral possibilities easier to generate and combine, increasing the importance of specifying when an assistant should explain, infer, suggest, remember, escalate, or remain silent \cite{rheu2021systematic,mou2024alexa,liao2019understanding}. Improving model accuracy alone does not resolve these interactional boundaries.

\subsection{Risk-Adaptive Conduct as a Lens for Consequential AI Assistance}

The findings across the staged interaction suggest that appropriate assistance is not defined by a universally high or low level of intervention. Participants did not consistently prefer either a proactive assistant or a passive one. Instead, the desired function of the assistant changed with the interaction. During routine navigation, brief orientation reduced uncertainty. During verification, assistance was valued when it made critical information easier to inspect. Near final authorization, participants expected the assistant to reduce initiative and allow the user to retain responsibility for commitment.

We conceptualize this changing relationship as \emph{risk-adaptive conduct}. Risk-adaptive conduct describes the adjustment of AI behavior according to the consequence of the current action and the user's remaining opportunities to inspect, reconsider, revise, and authorize it. Importantly, this is not equivalent to increasing the number or severity of warnings as risk rises. Participants did not ask for progressively more intervention. In some cases, increasing consequence instead called for less socially expressive and less proactive behavior.

This distinction shifts attention from how much assistance an AI system provides toward what function that assistance serves at a particular moment. The same proactive suggestion may help a user recover from uncertainty during navigation but feel intrusive near authorization. Similarly, conversational warmth may support initial engagement while appearing inappropriate when a financial commitment is imminent. Risk-adaptive conduct therefore treats appropriate AI behavior as temporally situated rather than as a fixed assistant personality.

Participants' acceptance of deliberate pauses also helps explain how this adaptation can operate near commitment. HCI research has described \emph{productive friction} as interactional friction that intentionally slows action in order to create space for reflection or reconsideration \cite{cox2016design}. In our study, participants valued confirmation, modification, cancellation, and visible pending states when these mechanisms preserved opportunities to reconsider before execution. Such pauses differ from poor usability because they are concentrated at consequential moments and maintain a clear route forward. In fluent conversational systems, where turn-taking can create momentum toward the next action, productive friction can interrupt that momentum and return temporal control to the user.

Risk-adaptive conduct thus brings together three mechanisms visible across our findings. \emph{Process certainty} preserves users' understanding of transaction state. \emph{Bounded AI influence} limits how strongly the assistant shapes social and decisional momentum. \emph{Productive friction} preserves time and reversibility near commitment. Together, these mechanisms support financial agency by keeping consequential decisions inspectable, bounded, and explicitly user-authorized.

\subsection{Participant-Informed Design Implications}

The Phase 2 reconfiguration activity provides a more concrete account of how these principles might be translated into interaction design. Participants did not simply indicate whether they liked SafeVoice. They reconsidered the behaviors they had encountered and articulated which forms of guidance, visibility, social expression, initiative, memory, and human support they wanted to retain, reject, or constrain. We therefore treat the following implications as participant-informed design directions rather than validated or universal requirements.

A first implication is that assistance should remain \emph{selective and inspectable}. Participants welcomed orientation when the next action was unclear but often resisted continuous narration once they understood how to proceed. As the transaction moved toward verification, speech alone became insufficient. Recipient identity, transfer amount, transaction state, and whether an action had been submitted needed to remain persistently available. Consequential voice systems should therefore combine spoken guidance with stable visual representations instead of treating conversational fluency as a substitute for inspectability.

A second implication is that systems should preserve \emph{reversibility and opportunities for reconsideration}. Participants valued modification, cancellation, confirmation, and visible pending states because these features made clear that commitment had not yet occurred. Near actions that were difficult to reverse, some additional interaction cost was acceptable when it created meaningful time to inspect or reconsider. Productive friction should therefore be placed selectively around consequential commitments rather than added throughout routine interaction.

A third implication concerns \emph{bounded decisional and socioaffective influence}. Participants distinguished between AI that explains, checks, and reminds and AI that recommends, reassures, or implicitly advances a financial decision. Social warmth was acceptable during routine interaction, whereas praise, reassurance, and casual encouragement were often resisted near authorization. Likewise, participants wanted the assistant to communicate the limits of what it could judge rather than imply that it could determine whether a recipient or transaction was trustworthy. The assistant's role should therefore become more explicit and restrained as commitment approaches.

Finally, participants' Phase 2 responses show that boundaries around assistance extend beyond the immediate transaction. Memory, personalization, and human support were acceptable only when their operation remained visible and controllable. Remembering frequent recipients could reduce interaction effort while raising concerns about retention and inference. Human support was valued as a fallback, but participants wanted handoff to be explicitly initiated and wanted clarity about what information another person could access. Memory, personalization, context sharing, and human escalation should therefore be designed as visible user choices rather than invisible background capabilities.

Table~\ref{tab:5} summarizes these expectations from the Phase 2 reconfiguration activity and connects them to corresponding design considerations.

\begin{table}[t]
\caption{Participant expectations for consequential AI voice assistance derived from the Phase 2 reconfiguration activity.}
\label{tab:5}
\small
\renewcommand{\arraystretch}{1.10}
\begin{tabularx}{\linewidth}{
@{}
>{\raggedright\arraybackslash}p{0.20\linewidth}
>{\raggedright\arraybackslash}p{0.42\linewidth}
>{\raggedright\arraybackslash}X
@{}
}
\toprule
\textbf{Dimension}
&
\textbf{Participant expectation}
&
\textbf{Design consideration}
\\
\midrule

Guidance
&
Provide orientation when the next step is unclear, but avoid narrating routine actions once users can proceed independently.
&
Make voice guidance selective, concise, and easy to bypass.
\\

Transaction state
&
Keep recipient, amount, current state, and submission status available for repeated inspection.
&
Pair spoken assistance with persistent visual transaction information.
\\

Reversibility
&
Preserve opportunities to modify, cancel, pause, and reconfirm before commitment.
&
Maintain visible recovery paths and deliberate pauses near difficult-to-reverse actions.
\\

Social expression
&
Allow conversational support during routine interaction, but avoid reassurance, praise, or persuasive warmth near authorization.
&
Shift toward a more formal and restrained register as commitment approaches.
\\

AI initiative
&
Allow AI to explain, check, and remind without recommending whether users should proceed or deciding on their behalf.
&
Keep the assistant's decisional role explicit and bounded.
\\

Memory and human support
&
Make retention, personalization, context sharing, and human involvement visible and subject to user choice.
&
Keep memory optional and make human handoff explicit and user-initiated.
\\

\bottomrule
\end{tabularx}
\end{table}

Together, these participant expectations reinforce that consequential voice assistance should adapt primarily in \emph{function}, rather than simply in intensity. As users approach commitment, appropriate support may shift from helping them move forward toward helping them inspect, reconsider, and retain authority over what happens next. In this sense, risk-adaptive conduct does not prescribe a linear increase in intervention. It describes a redistribution of AI conduct around changing needs for orientation, verification, restraint, and user authorization.

\section{Limitations and Future Work}

This study has several limitations that bound the interpretation of our findings and suggest directions for future research.

First, SafeVoice was evaluated as a design probe within a simulated mobile-banking transaction rather than through real financial use. This approach enabled participants to reflect on consequential AI assistance without experiencing actual financial consequences, but the staged scenario may not fully reproduce the emotional, social, and practical stakes of real transactions. Our findings should therefore be interpreted as insights into how older adults negotiate acceptable AI behavior, rather than evidence of improved financial safety or banking outcomes. Future work should examine these participant-informed design considerations through higher-fidelity prototypes and longitudinal deployments.

Second, the participant group, although engaged and experienced with smartphones, was relatively small and recruited from local later-life communities. Participants varied in their familiarity with mobile banking and conversational technologies, but the sample does not capture the full diversity of older adults' digital experiences, socioeconomic conditions, or relationships with financial services. These factors constrain the generalizability of the findings and motivate future research involving broader populations and contexts.

Third, this study explored expectations and boundaries around AI assistance through a qualitative design-probe approach. While this approach allowed participants to articulate nuanced preferences and concerns, it does not measure long-term trust calibration, behavioral adaptation, or actual decision outcomes during real financial activities. Future studies should investigate how expectations identified here evolve through repeated interaction and whether risk-adaptive conduct can support sustained user agency over time.

Fourth, SafeVoice combined LLM-generated dialogue with voice interaction and persistent visual transaction information. Because we focused on a single prototype implementation, we cannot isolate the effects of generative language, voice interaction, and multimodal presentation on participants' responses. Future work should compare alternative implementations and examine how different forms of AI uncertainty, error recovery, and assistance strategies influence user expectations in consequential contexts.

Future research should build on these findings by implementing participant-informed AI behaviors in more realistic settings and examining how trust, resistance, and user agency evolve through longer-term interaction. Beyond mobile banking, these insights may inform the design of consequential AI systems where assistance must adapt to changing levels of user responsibility and action consequence.

\section{Conclusion}

The SafeVoice findings show that older adults did not evaluate generative voice assistance as uniformly helpful or intrusive. They accepted brief orientation when it reduced search effort, expected persistent visual state and reversible controls during verification, and preferred formal prompting followed by waiting at final authorization. Their resistance to continuous narration, reassurance, unsolicited initiative, automatic memory, and opaque human handoff located the limits of assistance as clearly as their positive preferences.

These situated judgments motivate \emph{risk-adaptive conduct}: the assistant's role should change with the consequence of the action and the agency the user still needs to exercise. Higher consequence does not simply call for more speech, more warning, or stronger intervention. It calls for a different allocation of functions across voice, screen, and user action so that recognized input, approved information, and executed action remain distinguishable. In this account, restraint, delay, and explicit role limits are not deficits in conversational capability; they are possible resources for preserving inspection, refusal, and personal authorization.

Future work should test these participant-informed propositions rather than treat them as validated effects. Higher-fidelity and longitudinal studies can examine a broader range of banking tasks and more diverse older adults. Controlled comparisons among LLM-generated voice, scripted voice, and screen-only interaction can separate generative, modality, and domain effects. Deployment-oriented research with financial institutions is also needed to connect interactional agency with authentication, accountability, data retention, regulatory requirements, and transparent human-support handoff.

\bibliographystyle{ACM-Reference-Format}
\bibliography{safevoice_references}

\end{document}